\documentclass[pdflatex,sn-nature,iicol]{sn-jnl}

\usepackage{amsmath,amssymb,amsfonts}
\usepackage{acronym}
\usepackage{braket}
\usepackage{graphicx}
\usepackage[normalem]{ulem}
\usepackage{cancel}
\usepackage{tikz}

\DeclareMathOperator{\Tr}{Tr}

\definecolor{TreeInk}{HTML}{202A32}
\definecolor{TreeLine}{HTML}{65717C}
\definecolor{TreeBlue}{HTML}{216987}
\definecolor{TreeWash}{HTML}{E4F1F5}
\definecolor{TreeFault}{HTML}{B5541C}

\tikzset{
  protocol tree/.style={
    x=9mm, y=9mm,
    every node/.style={
      font=\fontencoding{T1}\fontfamily{phv}\fontsize{8}{9.6}\selectfont,
      text=TreeInk
    }
  },
  protocol link/.style={
    circle, draw=TreeLine, fill=white, line width=0.55pt,
    minimum size=4.2mm, inner sep=0pt
  },
  distilled link/.style={protocol link, draw=TreeBlue, fill=TreeWash},
  protocol branch/.style={draw=TreeLine, line width=0.55pt, line cap=round},
  protocol annotation/.style={inner sep=2pt},
  faulty link/.style={draw=TreeFault, line width=1.1pt},
  chain node/.style={
    rectangle, rounded corners=0.6mm, draw=TreeLine, fill=white, line width=0.55pt,
    minimum size=3.6mm, inner sep=0pt
  },
  chain fiber/.style={draw=TreeLine, line width=0.55pt},
  chain guide/.style={draw=TreeLine, line width=0.4pt, densely dotted}
}

\unnumbered
\newcommand{\secref}[1]{``\nameref{#1}''}
\setcitestyle{super,open={},close={}}

\begin{document}

\acrodef{heg}[HEG]{heralded entanglement generation}
\acrodef{dejmps}[DEJMPS]{Deutsch et al.}
\acrodef{bbpssw}[BBPSSW]{Bennett et al.}
\acrodef{bcnot}[BCNOT]{bilateral controlled-NOT}

\title{Efficient design of quantum repeater protocols under realistic noise}

\author*[1]{\fnm{Lorenzo} \sur{La Corte}}\email{lorenzo.la.corte@usi.ch}
\author[2]{\fnm{Pritam} \sur{Halder}}
\author[3]{\fnm{Kenneth} \sur{Goodenough}}
\author[4]{\fnm{Marii} \sur{Koyama}}
\author[5]{\fnm{Siddhartha} \sur{Santra}}
\author[1]{\fnm{Patrick} \sur{Eugster}}
\author[2]{\fnm{David} \sur{Elkouss}}

\affil[1]{\orgdiv{Computer Systems Institute},
  \orgname{Università della Svizzera italiana},
  \orgaddress{\city{Lugano}, \country{Switzerland}}}
\affil[2]{\orgdiv{Networked Quantum Devices Unit}, \orgname{Okinawa Institute of Science and Technology (OIST)},
  \orgaddress{\city{Okinawa}, \country{Japan}}}
\affil[3]{\orgdiv{Naturwissenschaftlich-Technische Fakult\"{a}t},
  \orgname{Universit\"{a}t Siegen},
  \orgaddress{\city{Siegen}, \country{Germany}}}
\affil[4]{\orgdiv{Graduate School of Media and Governance},
  \orgname{Keio University},
  \orgaddress{\city{Kanagawa}, \country{Japan}}}
\affil[5]{\orgdiv{Department of Physics and CoE-QUICST},
  \orgname{Indian Institute of Technology, Bombay},
  \orgaddress{\city{Powai}, \state{Maharashtra}, \country{India}}}

\abstract{ 
Quantum repeater chains form the backbone of quantum networks, motivating the study of their performance in realistic settings. 
Such studies typically resort to simplified error models 
or to computationally expensive simulations.
This makes it challenging to study chains in which entanglement is generated according to recent demonstrations (e.g., using trapped ions\cite{Liu_2026}),
where noise is best described as a combination of amplitude damping and Pauli noise.
Here, we show that such noise processes can still be tracked efficiently, by generalizing the Pauli--Fourier representation often used for Pauli noise to also include amplitude damping,
and implementing it in an efficient algorithm.
This allows us to design protocols that deliver entangled states even when simplified models predict otherwise.
We show that combining a cutoff with distillation or postselection can enable entanglement distribution in regimes where neither mechanism alone suffices, highlighting how our work can guide the efficient design of quantum repeater protocols.
}

\maketitle

\section{Introduction}\label{sec:introduction}

By distributing entanglement across multiple links, quantum repeaters extend the reach of entanglement-based applications, notably quantum key distribution and distributed quantum computing~\cite{Ekert_1991,Yin_2017,Zhou_2023,Cuomo_2020,Wehner_2018,Azuma_2023}.
An entanglement distribution protocol delivers end-to-end entanglement across the end nodes of a repeater chain as follows.
Adjacent nodes generate entangled pairs (\emph{elementary links}), and intermediate nodes (repeaters) progressively extend the range of entanglement via \emph{entanglement swapping}~\cite{Briegel_1998,Munro_2015,Su_2016}.
Noise and operational errors can degrade entanglement to the point where it is no longer useful.
To tackle these effects, \emph{entanglement distillation} consumes multiple pairs shared by the same nodes in attempt to produce one of higher quality~\cite{Bennett_1996,Deutsch_1996,Fujii_2009,Kalb_2017}.
Optical Bell measurements typically distinguish only a subset of outcomes, limiting the success probability of swapping~\cite{Goebel_2008,Liu_2021,vanLeent_2022}.
Even when all four outcomes can be distinguished, repeaters can use \emph{postselection} to accept only those Bell outcomes known to yield states of higher quality~\cite{Song_2014,Davies_2025}.
When swapping or distillation fails, both input pairs are lost and must be prepared again, forcing entire earlier stages of a protocol to be reattempted.
These retries compound the effects of exponential loss in fiber; recent experiments report success probabilities for \ac{heg} of the order of $10^{-5}$--$10^{-3}$ per attempt~\cite{Main_2025,Saha_2025,Liu_2026}.
In each swap or distillation round, the first pair produced waits in memory for the second.
A \emph{cutoff} can bound the time a pair waits in memory before being discarded, limiting decoherence at the cost of higher delivery times~\cite{Li_2021,Inesta_2023,Cacciapuoti_2024}.
A similar tradeoff is introduced by distillation and postselection.
All these operations must be heralded, with the delays of classical communication exposing pairs to further decoherence.

The quality of the end-to-end entanglement depends on how nodes combine and order all these operations.
The \emph{optimal protocol} depends on the underlying hardware characteristics and the requirements of the application consuming the entanglement~\cite{Li_2021,Inesta_2023,Haldar_2024_RL,LaCorte_2025}.

All these aspects raise the problem we address in this work: 
it is challenging to derive a \emph{deterministic and computationally tractable evaluation of protocols combining all these operations, 
while capturing the physical processes and hardware characteristics that arise in actual experimental setups.}
Solving this problem requires predicting, for each candidate protocol, the delivery time and the delivered state under the noise of the hardware at hand.
This entails many challenges, including computational complexity. A single delivery can involve hundreds of thousands of retries, and the number of protocols that can possibly deliver entanglement grows rapidly with the number of nodes.
Efficient deterministic methods exist~\cite{Brand_2020,Li_2021,LaCorte_2025}, but they typically describe every link as a Werner state, i.e., by its fidelity alone.
This description does not capture two prominent features of near-term quantum network nodes: amplitude damping in memories~\cite{Haeffner_2005,Kurpiers_2018,Otten_2021,Bradley_2022,Liu_2026}
and the structure of source errors~\cite{Humphreys_2018,Hermans_2023,Liu_2026}.
In this work, we address this problem for chains whose links are X states~\cite{Yu_2007,Rau_2009}.
This family brings the model close to physical setups: it describes the pairs heralded by common experimental sources together with their errors, and it is preserved by Pauli noise, amplitude damping, swapping and distillation.

To this end, we build upon the following related work.
Li et al.\cite{Li_2021} propose a deterministic algorithm that recursively computes the delivery-time distribution of the end-to-end link and its average state at each delivery time, by combining the distributions of the input links through convolutions.
Its computational cost per swap or distillation round is quasilinear in the number of time bins considered.
However, for simplicity, they model all links as Werner states. 
La Corte et al.\cite{LaCorte_2025} use this algorithm within the same Werner state model and perform a Bayesian search for the optimal ordering of swaps and placement of distillation in heterogeneous chains.
Davies et al.~\cite{Davies_2025} bound the error introduced by Werner and Bell-diagonal twirled-state approximations for repeater chains with entanglement swapping.
These approximations assume that the state is twirled at each step to a Werner (Bell-diagonal) state, making simulations and analytical description of repeater chains tractable but unable to capture the effects of amplitude damping.
Mondal et al.\cite{Mondal_2025} derive a state representation capable of tracking the effect of amplitude damping, and compare its performance against its local Pauli-twirled version; however, their work is limited to homogeneous chains with entanglement swapping.

We give the following contributions.
\begin{itemize}
    \item We generalize the Pauli--Fourier representation of Bell-diagonal states~\cite{goodenough2024noise} to X states,
    allowing us to track the evolution of two-qubit states under Pauli noise and amplitude damping.
    In this representation, we derive simple bilinear update rules for entanglement swapping and distillation.
    \item We derive a deterministic algorithm that efficiently evaluates protocols combining postselected and non-postselected entanglement swapping, distillation and cutoffs, supporting hardware setups and memory processes commonly arising in experiments, and accounting for possibly heterogeneous nodes or links and classical communication delays.
    \item Using parameters from recent experiments~\cite{Saha_2025,Liu_2026,Bradley_2022}, we study how the optimal choice of swap order, distillation placement, cutoff and postselection strategy depends on the sources and memories at hand.
\end{itemize}

Our main findings are the following.
\begin{itemize}
    \item Amplitude damping can change both the performance of entanglement distribution and which protocol performs best.
    \item Distillation is particularly useful for suppressing source errors, but can be detrimental when stored pairs decohere while additional pairs are prepared.
    Cutoffs limit this decoherence and are particularly useful when the mean time to prepare an elementary link is comparable to the lifetime of the memory qubits.
    Together, distillation and cutoffs can yield a positive secret-key rate or an entangled state in regimes where the best protocol doing only swaps fails to do so.
    \item When the source states are not Bell diagonal, postselection can yield an entangled average state even when accepting all outcomes gives a separable one.
\end{itemize}

The remainder of the paper is organized as follows.
In Results, we introduce the X-state representation and the algorithm, and present the results of our study.
In Methods, we show how we track the evolution of X states under memory noise, swapping, postselection and distillation; we describe our algorithm, validate it against Monte Carlo simulations and present our bruteforce and Bayesian searches for optimal protocols.

\section{Results}\label{sec:results} 

\subsection{Pauli--Fourier representation of X states}\label{sec:x-dist-example}\label{sec:real-x}

In the computational basis $(\ket{00},\ket{01},\ket{10},\ket{11})$, the X states considered in this work have the form
\begin{equation}\label{eq:x-matrix}
  \widetilde\rho =
  \begin{pmatrix}
    a & 0 & 0 & w \\
    0 & b & z & 0 \\
    0 & z & c & 0 \\
    w & 0 & 0 & d
  \end{pmatrix},
\end{equation}
where $a,b,c,d,w,z\in\mathbb{R}$. 
In general, the coherence terms $w$ and $z$ of an X state can be complex; when their phases are known, calibrated local $Z$ rotations can make both real.
Therefore, we track real X states throughout the execution of protocols.

The tilde denotes an unnormalized state.
An operation acting on normalized states produces a state $\widetilde\rho$ with success probability $p~=~\Tr(\widetilde\rho)$; the normalized output is $\rho=\widetilde\rho/p$.
We discretize time into bins indexed by $t$. At each step of the protocol, we track the probability of delivery at time $t$ and the average link state conditioned on delivery at that time.

In the Pauli--Fourier representation, we describe \(\widetilde\rho\) by the coordinates
\begin{equation}
  \mathbf c = (c_{II},c_{IZ},c_{ZI},c_{ZZ},c_{XX},c_{YY})^{\mathsf T},\label{eq:x-coordinates}
\end{equation}
of its expansion in tensor products of Pauli operators
\begin{equation}
    \widetilde\rho = \tfrac14\sum_{P\otimes Q\in\mathcal S} c_{PQ}(P\otimes Q),
    \quad
    c_{PQ} = \operatorname{Tr}\!\left[\widetilde\rho(P\otimes Q)\right],
  \label{eq:x-coordinate-trace}
\end{equation}
where \(\mathcal S=\{I\otimes I,I\otimes Z,Z\otimes I,Z\otimes Z,X\otimes X,Y\otimes Y\}\), as we shall show shortly. 
We call the two qubits of a link its left and right \emph{endpoints};
the first and second Pauli factors act on the left and right endpoints, respectively.
The name ``Pauli--Fourier'' reflects the Fourier representation of Pauli noise on the Pauli group modulo phase, as discussed in Methods, \secref{sec:x-basis-conversion}.
In these coordinates, a normalized Bell-diagonal state has $\mathbf c=(1,0,0,c_{ZZ},c_{XX},c_{YY})$. A Werner state with fidelity $F$ to $\ket{\Phi^+}$ has $\mathbf c=(1,0,0,\mathsf{w},\mathsf{w},-\mathsf{w})$, where $\mathsf{w}=(4F-1)/3$ is the Werner parameter.
As with Werner and Bell-diagonal twirling~\cite{Davies_2025}, 
any two-qubit state, such as a heralded link state,
can be brought to X form by local operations and classical communication.
In particular, a shared fair coin toss can be used to decide whether a $Z$ gate is applied to both endpoints, giving on average 
\[
  \mathcal T(\rho)=\tfrac12\bigl[\rho+(Z\otimes Z)\rho(Z\otimes Z)\bigr].
\]
The resulting state is an X state, since the twirling operation removes coherences between the even- and odd-parity subspaces.
If the phases of the remaining coherences are known, local $Z$ rotations bring the state to the real form of Eq.~\eqref{eq:x-matrix}.

\subsection{Class of protocols considered}

Following La Corte et al.\cite{LaCorte_2025}, we encode the swap order and distillation placement in a binary tree, which we call a \emph{swap--distill tree};
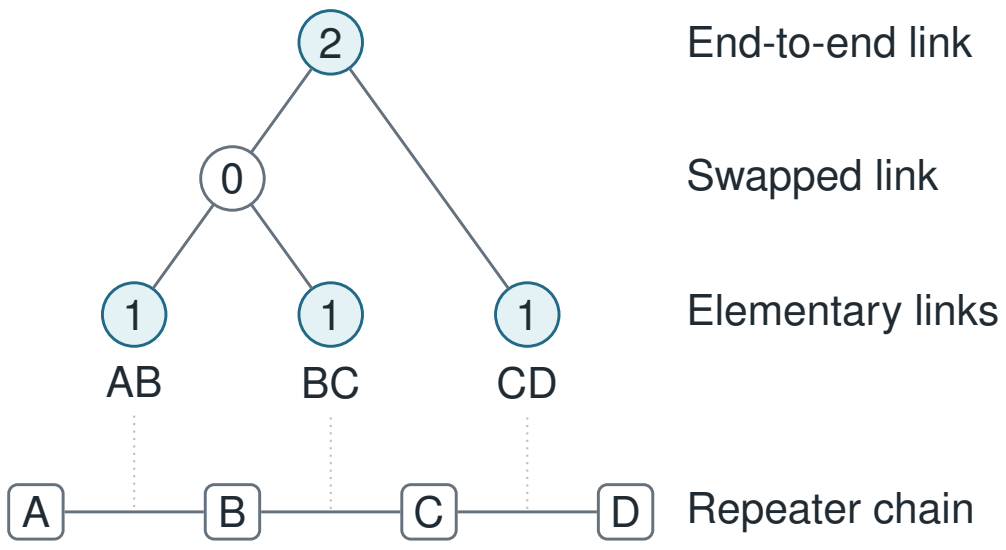
\begin{figure}[tb]
  \centering
  \begin{tikzpicture}[protocol tree, x=13mm]
    \foreach \i/\name in {0/A,1/B,2/C,3/D} {
      \node[chain node] (node-\i) at (\i-0.5,-1.45) {\name};
    }
    \draw[chain fiber] (node-0)--(node-1)--(node-2)--(node-3);
    \node[distilled link] (root) at (1,2) {2};
    \node[protocol link] (left) at (0.5,1) {0};
    \node[distilled link] (leaf-0) at (0,0) {1};
    \node[distilled link] (leaf-1) at (1,0) {1};
    \node[distilled link] (leaf-2) at (2,0) {1};
    \draw[protocol branch] (root)--(left) (root)--(leaf-2) (left)--(leaf-0) (left)--(leaf-1);
    \foreach \i/\span in {0/AB,1/BC,2/CD} {
      \node[anchor=north] (span-\i) at (leaf-\i.south) {\span};
      \draw[chain guide, opacity=0.45] (span-\i.south)--(\i,-1.45);
    }
    \node[protocol annotation, anchor=west] at (2.75,2) {End-to-end link};
    \node[protocol annotation, anchor=west] at (2.75,1) {Swapped link};
    \node[protocol annotation, anchor=west] at (2.75,0) {Elementary links};
    \node[protocol annotation, anchor=west] at (2.75,-1.45) {Repeater chain};
  \end{tikzpicture}
  \caption{\textbf{Swap--distill tree for a four-node repeater chain.} The leaves represent the three elementary links of the chain $A$--$D$. Each internal vertex joins its two child links by a swap: $AB$ and $BC$ are swapped at node $B$, and the resulting link $AC$ is swapped with $CD$ at node $C$. The label in each vertex gives the number of distillation rounds applied to its link. Blue marks links that are distilled.}
  \label{fig:binary_tree_notation}
\end{figure}
we show an example in Fig.~\ref{fig:binary_tree_notation} and discuss it below.

\textbf{Generation.} 
An elementary link is represented as a leaf of the swap--distill tree. 
Its associated waiting time follows a geometric distribution, with probability \(p_{\mathrm{gen}}\) of successful \ac{heg}.
We consider possibly heterogeneous repeater chains:
elementary links can be generated as different X states,
and with different generation probabilities.
In addition to accounting for differences in source and detector efficiencies, heterogeneous generation probabilities are also a proxy to consider repeater chains with unevenly spaced nodes, as longer distances cause greater photon loss and reduce the probability of a successful generation attempt~\cite{LaCorte_2025}.

\textbf{Swapping.} 
A swap is represented in the swap--distill tree as an internal vertex with two child links. %
Let \(\mathbf a\) and \(\mathbf b\) denote the coordinates (see Eq.~\eqref{eq:x-coordinates}) of the two adjacent links involved in a swap.
We measure their inner qubits in the Bell basis and apply the corresponding Pauli correction to the right output qubit.
If we accept all four outcomes (non-postselected swap), the resulting coordinates are
\begin{equation}\label{eq:x-swap}
  \widetilde{\mathbf c}_{\mathrm{swap}}
    =\begin{pmatrix}
        a_{II}b_{II}\\
        a_{IZ}b_{ZZ}\\
        a_{ZI}b_{II}\\
        a_{ZZ}b_{ZZ}\\
        a_{XX}b_{XX}\\
        -a_{YY}b_{YY}
      \end{pmatrix}.
\end{equation}
\textbf{Postselection.} At each swap, the protocol can specify which Bell outcomes to accept. 
This is relevant in the presence of an amplitude damping channel, as the corrected states associated with the $\Phi^\pm$ and $\Psi^\pm$ outcomes need not be locally unitarily equivalent.
In Methods, \secref{sec:swapping}, we provide the update rule for any accepted set of Bell outcomes.

\textbf{Distillation.} 
The label on each vertex of a swap--distill tree represents the rounds of distillation applied to that link.
We use the \ac{dejmps} recurrence~\cite{Deutsch_1996}. 
In Methods, \secref{sec:purification-choice}, we explain this choice and derive update rules also for the \ac{bbpssw} recurrence\cite{Bennett_1996}.
\ac{dejmps} applies opposite rotations \(R_X(\pm\pi/2)\) to the two endpoints of each input pair.
It then applies a bilateral controlled-NOT (BCNOT) from pair \(\mathbf a\) to pair \(\mathbf b\), and measures both qubits of \(\mathbf b\) in the $Z$ basis, keeping \(\mathbf a\) only when the two measurement outcomes agree.
Summing the two accepted outcomes gives the unnormalized coordinates
\begin{equation}\label{eq:x-dejmps}
  \widetilde{\mathbf c}_{\mathrm{DEJMPS}}
    =\frac12\begin{pmatrix}
        a_{II}b_{II}+a_{YY}b_{YY}\\
        0\\
        0\\
        -(a_{YY}b_{II}+a_{II}b_{YY})\\
        a_{XX}b_{XX}+a_{ZZ}b_{ZZ}\\
        -(a_{ZZ}b_{XX}+a_{XX}b_{ZZ})
      \end{pmatrix}.
\end{equation}
The first coordinate equals the trace of the unnormalized output state; thus, for normalized inputs ($a_{II}=b_{II}=1$), a round of DEJMPS succeeds with probability \((1+a_{YY}b_{YY})/2\).

\textbf{Cutoff.} 
A cutoff \(C\) imposes a condition on the two links involved in a swap or a distillation round. 
Two pairs
produced at times \(t_1\) and \(t_2\) are admitted for the operation if \(|t_1-t_2|\le C\).
We call the one produced first the \emph{earlier} link and the other the \emph{later} link; the cutoff thus bounds the time the earlier link waits in memory\cite{Li_2021}. 
If the condition is not satisfied, both pairs are discarded (cutoff \emph{abort}). 
A protocol without a cutoff has \(C=\infty\).

\textbf{Classical communication.} 
A cutoff abort or a failure or success of an operation is heralded to the involved nodes using classical signals. We assume a known upper bound $t_c$ on this signaling delay, set by the distance the signals have to cover.
Therefore, an operation attempt finishes at time $\max(t_1,t_2)+t_c$, with the earlier and later links decaying in memory for $|t_1-t_2|+t_c$ and $t_c$, respectively. 
After a cutoff abort, both preparations restart at $\min(t_1,t_2)+C+t_c$.

\textbf{Heterogeneous memory noise.} 
While a link is stored in memory, each endpoint $k$ undergoes an amplitude damping channel $\mathcal A_{\eta_k}$ followed by a Pauli channel $\mathcal P_k$,
i.e., $\mathcal E_k=\mathcal P_k\circ\mathcal A_{\eta_k}$.
In the Pauli basis ordered as $(I,X,Y,Z)$, the transfer matrix of $\mathcal E_k$ maps input Pauli components (columns) to output components (rows) as 
\begin{equation}\label{eq:memory-transfer}
  \mathbf{T}_k = \begin{pmatrix}
      
    1 & 0 & 0 & 0 \cr
    0 & \mu_X\sqrt{\eta} & 0 & 0 \cr
    0 & 0 & \mu_Y\sqrt{\eta} & 0 \cr
    \mu_Z(1-\eta) & 0 & 0 & \mu_Z\eta \cr
    \end{pmatrix} ,
\end{equation}
where $\eta_k(\Delta t)$ is the excited-state survival probability of a qubit stored in memory for a time $\Delta t$, and $\mu_{P,k}(\Delta t)$ is the Pauli-channel eigenvalue for $P\in\{X,Y,Z\}$. 
The first entry of the last row is called the \emph{population shift} or \emph{bias}, and makes the channel non-unital. This is the component that a Bell-diagonal representation cannot track.

\textbf{Assumptions.}
We assume the two inputs of a swap or a distillation round are prepared independently and in parallel from the start of each attempt.
We assume that each node has enough memory qubits and \ac{heg} capacity to run these instances concurrently; the required capacity depends on the protocol.
We treat the application of local gates and measurements as instantaneous. 

\subsection{Efficient evaluation of protocols}\label{sec:protocol-evaluation}

For each link and each time $t$, we track the probability of delivery at $t$ and the average Pauli--Fourier coordinates conditioned on delivery at that time.
A swap or distillation round combines two such distributions.
To keep the computation finite, we keep only the first $t_{\mathrm{trunc}}$ time bins of each distribution---defined here as our \emph{time horizon}.
At the \ac{heg} success probabilities reported in recent experiments~\cite{Main_2025,Saha_2025,Liu_2026}, delivering end-to-end entanglement can require hundreds of thousands of attempts.
To capture most of the probability for a protocol to deliver end-to-end entanglement, $t_{\mathrm{trunc}}$ has to scale at least as $1/p_{\mathrm{gen}}$.
This motivates the need for an algorithm that is efficient in $t_{\mathrm{trunc}}$ and in the number of nodes of the chain.

Following Appendix~B of Li et al.\cite{Li_2021}, we factorize the update rules in Eqs.~\eqref{eq:x-swap} and~\eqref{eq:x-dejmps} and reuse running sums over production times.
This reduces the cost of evaluating a single swap or distillation attempt from quadratic to linear in $t_{\mathrm{trunc}}$, making it practical to evaluate protocols that require many attempts to succeed.
Accounting for repeated attempts with fast Fourier transforms gives a total cost of $\mathcal O(t_{\mathrm{trunc}}\log t_{\mathrm{trunc}})$ per swap or distillation round.
In Methods, we derive the efficient algorithm (\secref{sec:readiness-factorization}) and check it against density-matrix simulations (\secref{sec:validation}).

\begin{figure}[tb]
  \centering
  \includegraphics[width=0.94\linewidth]{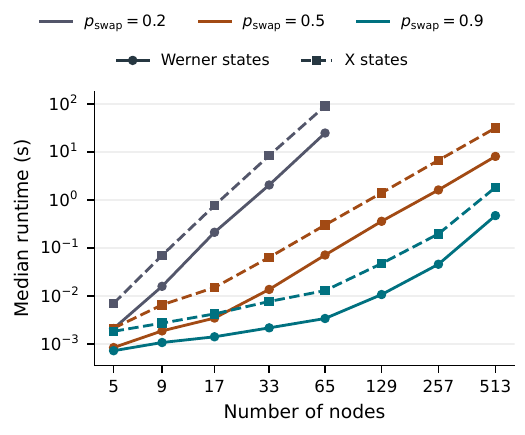}
  \caption{\textbf{Runtime of the Werner and X-state evaluations for nested swapping.}
  All elementary links start in $\ket{\Phi^+}$ and are generated with probability $p_{\mathrm{gen}}=0.1$ per attempt.
  The Werner model uses depolarizing memory noise, with the Werner parameter decaying at rate $1/t_{\mathrm{coh}}$.
  For each chain with swap success probability $p_{\mathrm{swap}}$, the coherence time is $t_{\mathrm{coh}}=500/p_{\mathrm{swap}}^{n-1}$ bins and the common cutoff is $C=\lfloor42/p_{\mathrm{swap}}^{n-1}\rfloor$ bins. 
  The X-state model uses amplitude damping at rate $1/t_{\mathrm{coh}}$ and depolarizing noise at rate $1/(2t_{\mathrm{coh}})$ per memory.
  Each point reports the median wall-clock time of three complete evaluations on commodity hardware (4.5\,GHz peak clock frequency).
  At each point, both algorithms use the same time horizon, chosen to capture at least 99\% of the delivery probability.}
  \label{fig:chain-runtime}
\end{figure}
In Fig.~\ref{fig:chain-runtime}, we compare the runtime of our algorithm for X states with that of Li et al.\ for Werner states\cite{Li_2021} on nested swapping protocols.
For 513 nodes and a swap success probability $p_{\mathrm{swap}}=0.5$, where $t_{\mathrm{trunc}}=2^{22}$ bins, the median runtimes are 31.7 and 8.13~s for the X- and Werner-state evaluations, respectively.
Across the tested chain sizes and swap probabilities, the X-state evaluation takes 2.53 to 4.65 times as long as the Werner-state evaluation, with the advantage of capturing a broader class of states and noise processes.

\textbf{Figures of merit.} Following Vardoyan and Wehner\cite{Vardoyan_2022}, we give a \emph{score} to a protocol by multiplying its delivery rate by a measure of the quality of the average delivered state.
For quantum key distribution, this measure is the \emph{asymptotic BBM92 secret fraction}\cite{Bennett_1992} in secret bits per pair, which gives the secret-key rate (SKR) of Eq.~\eqref{eq:bbm92-rate} as a score.
For other applications, we use the \emph{negativity} as a measure of entanglement.
The resulting \emph{negativity-based utility} $U_{\mathcal N}$ of Eq.~\eqref{eq:negativity-rate}, or simply \emph{utility}, is the negativity of the average delivered state per second.
The motivation for choosing these figures of merit is that both provide a score that accounts for waiting time and state quality, with the utility distinguishing entangled from separable outputs even when the SKR is zero.

\subsection{Hardware regimes for near-term repeater chains}\label{sec:hardware-regimes}

\begin{table}[t]
  \centering
  \caption{\textbf{Reference parameters for the two hardware models.} In the optimistic model, the slot duration is the midpoint heralding delay\cite{Li_2021,LaCorte_2025}; $p_{\rm gen}$  is taken from the losses measured by Agarwal et al.\cite{Agarwal_2014};  the memory lifetimes are taken from Bradley et al.\cite{Bradley_2022}. 
  In the trapped-ion model, we set $p_{\rm gen}=R\delta t$ using the heralding rate $R$ measured at $10\%$ excitation by Liu et al.~\cite{Liu_2026}. The mean wait is $\delta t/p_{\rm gen}$ in both models. $F_0=\bra{\Phi^+}\rho_0\ket{\Phi^+}$ is the fidelity of an elementary link.}
  \label{tab:hardware}
  \setlength{\tabcolsep}{3pt}
  \begin{tabular}{@{}lrr@{}}
    \hline
    Parameter & Optimistic model & Trapped ion \\
    \hline
    Link length & 10~km & 10~km \\
    Slot duration $\delta t$ & $50\,\mu\mathrm{s}$ & 5~ms \\
    $p_{\rm gen}$ & $2.7275\times10^{-3}$ & $6.545\times10^{-3}$ \\
    Mean wait & 18.33~ms & 0.764~s \\
    Reference fidelity $F_0$ & 0.970 & 0.8511 \\
    $T_1$ (s) & 2.40 & 1.16 \\
    $T_2$ (s) & 1.71 & 1.10 \\
    \hline
  \end{tabular}
\end{table}
We consider two hardware models, which differ in how the time to prepare an elementary link compares with the memory lifetime.
Table~\ref{tab:hardware} shows their reference parameters for elementary links, memories and local operations.
In Methods, \secref{sec:memory-noise}, Eq.~\eqref{eq:memory-lifetime-rates}, we show how we convert the memory lifetimes $T_1$ and $T_2$ into the decay rates of the two noise channels.

The first is an \emph{optimistic model} for metropolitan-scale repeater chains with \mbox{10-km} links.
Our model combines the fiber loss, source fidelity and memory lifetimes of different experiments~\cite{Agarwal_2014,Saha_2025,Bradley_2022},
and assumes deterministic swapping and midpoint heralding, so that each \ac{heg} attempt takes $L/c_{\mathrm{fiber}}=50\,\mu\mathrm{s}$.
Under these assumptions, an elementary link takes 18.33~ms to prepare on average, well within the memory lifetimes $T_1=2.40\,\mathrm{s}$ and $T_2=1.71\,\mathrm{s}$.
In this model, sources generate Werner states with $F_0=0.970$\cite{Saha_2025}.

The second is a \emph{trapped-ion model} for a chain with 10-km links, inspired by the long-lived remote ion--ion entanglement experiment of Liu et al.\cite{Liu_2026}.
Elementary links are heralded by their single-photon scheme,
\begin{equation}\label{eq:ion-source}
  \rho_{\rm id}(\alpha)=(1-\alpha)\ket{\Phi^+}\!\bra{\Phi^+}
                  +\alpha\ket{01}\!\bra{01},
\end{equation}
where $\alpha$ is the excitation probability. 
When both ions are excited, a detection can signal success even though the pair is unentangled; 
this error accounts for a fraction \(\alpha\) of the heralded pairs, and the remaining fraction \(1-\alpha\) are in the target Bell state \(\ket{\Phi^+}\).
At $\alpha=10\%$ excitation, Eq.~\eqref{eq:ion-source} gives a theoretical value of fidelity of $0.90$, higher than the average fidelity of $0.8511$ measured by Liu et al.~\cite{Liu_2026_data}.
To match the fidelity they measured, we apply a depolarizing channel to the idealized source state,
\begin{equation}\label{eq:ion-calibrated-source}
  \rho_0(\alpha)=v\rho_{\rm id}(\alpha)+(1-v)I_4/4 .
\end{equation}
This gives a visibility of $v\simeq0.925$ (see Supplementary Note~1).
The model uses the 1.16-s natural lifetime of the metastable $D_{5/2}$ state of $^{40}\mathrm{Ca}^{+}$ as a proxy for $T_1$ and infers $T_2$ from two-ion coherence measured in the experiment.
At $\alpha=10\%$ excitation, the measured heralding rate of $1.309$ pairs per second gives a mean preparation time of $0.764$~s, comparable to both memory lifetimes (Table~\ref{tab:hardware}).
This leads to strong decoherence of pairs stored in memory.
Motivated by the ion-swapping experiment of Krutyanskiy et al.~\cite{Krutyanskiy_2023}, we model imperfect Pauli corrections after an accepted swap by applying a single-qubit depolarizing channel to the right output qubit, with \(F_{\rm BSM}=0.95\) (see Supplementary Eq.~(S2)).

\subsection{Optimal protocols under dephasing and amplitude damping}\label{sec:metro-scaling}\label{sec:metro-search}
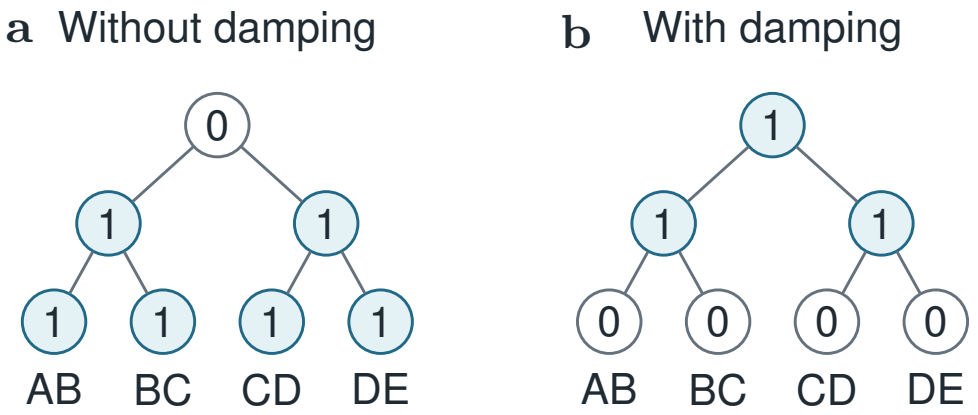
\begin{figure}[tb]
  \centering
  \begin{tikzpicture}[protocol tree, x=7.2mm, y=6.5mm]
    \foreach \offset/\panel/\heading/\leafround/\rootround in
      {0/a/Without damping/1/0,5.1/b/With damping/0/1} {
      \begin{scope}[shift={(\offset,0)}]
        \node[anchor=west,font=\bfseries\small] at (-.62,2.95) {\panel};
        \node at (1.5,2.95) {\heading};
        \ifnum\rootround=1
          \node[distilled link] (root) at (1.5,2) {1};
        \else
          \node[protocol link] (root) at (1.5,2) {0};
        \fi
        \node[distilled link] (left) at (.5,1) {1};
        \node[distilled link] (right) at (2.5,1) {1};
        \foreach \x/\span in {0/AB,1/BC,2/CD,3/DE} {
          \ifnum\leafround=1
            \node[distilled link] (leaf\x) at (\x,0) {1};
          \else
            \node[protocol link] (leaf\x) at (\x,0) {0};
          \fi
          \node[anchor=north] at (leaf\x.south) {\span};
        }
        \draw[protocol branch] (root)--(left)--(leaf0) (left)--(leaf1);
        \draw[protocol branch] (root)--(right)--(leaf2) (right)--(leaf3);
      \end{scope}
    }
  \end{tikzpicture}
  \caption{\textbf{Optimal distillation placement.}
    Protocols (see Fig.~\ref{fig:binary_tree_notation}) with the highest BBM92 secret-key rate among all swap--distill trees ($\beta=2$, no cutoff) for a five-node chain under the optimistic model (see Table~\ref{tab:hardware}).
    We consider fixed $T_2=1.71\,\mathrm{s}$.
    \textbf{a}, Without amplitude damping ($T_1=\infty$), distillation is performed on the elementary and intermediate links. 
    \textbf{b}, With amplitude damping ($T_1=2.40\,\mathrm{s}$), distillation is performed on the intermediate and the end-to-end link.}
  \label{fig:metro-scaling-search}
\end{figure}

In this numerical test, we study how amplitude damping changes the optimal placement of distillation.
We consider the optimistic model (Table~\ref{tab:hardware}) for a repeater chain of four links.
We compare two scenarios.
Scenario (i) assumes pure dephasing ($T_1=+\infty$, $T_2=1.71\,\mathrm{s}$), while (ii) includes amplitude damping ($T_1=2.40\,\mathrm{s}$, $T_2=1.71\,\mathrm{s}$).

We consider the space $P$ of all swap--distill trees without a cutoff (see Fig.~\ref{fig:binary_tree_notation}).
These represent all possible swapping orders and distillation placements, allowing for up to two distillation rounds on each link ($\beta=2$).
For this test, this space contains $|P|=10{,}935$ protocols (see Methods, \secref{sec:BayesianAlgorithm}, Eq.~\eqref{eq:tree-count}), which is the size of our search space.
We evaluate all protocols to find the one maximizing the SKR in each scenario.
Figure~\ref{fig:metro-scaling-search} shows the optimal protocols.
Under pure dephasing, the optimal protocol (tree~a) achieves $10.060$~bits/s. %
With amplitude damping, the optimal protocol (tree~b) achieves $7.300$~bits/s %
(see Supplementary Table~S1).

Both protocols use nested swapping, which has been shown to perform well in homogeneous chains~\cite{LaCorte_2025,Inesta_2023}, and both distill once the two intermediate links.
In scenario (i), without amplitude damping, the optimum also distills all four elementary links (tree~a).
This agrees with the recent finding that, under Pauli noise, it is beneficial to distill before swapping~\cite{LaCorte_2025},
since the success probability of distillation decreases with the fidelity of its input states, which is lower after swaps.
In scenario (ii), with amplitude damping, the optimal distillation placement moves from the elementary links to the end-to-end link (tree~b).
This suggests that, as amplitude damping becomes stronger, i.e., as $T_1$ decreases at fixed $T_2$, the optimal placement of distillation moves towards the end-to-end link  (Supplementary Fig.~S1).
This highlights a tradeoff between delivery time and secret-key fraction. Under pure dephasing, moving from tree~a to tree~b increases the secret-key fraction too little to compensate for the longer delivery time, whereas with amplitude damping the gain is large enough to increase the SKR.

\subsection{Heterogeneous repeater chains}\label{sec:localized-heterogeneity}
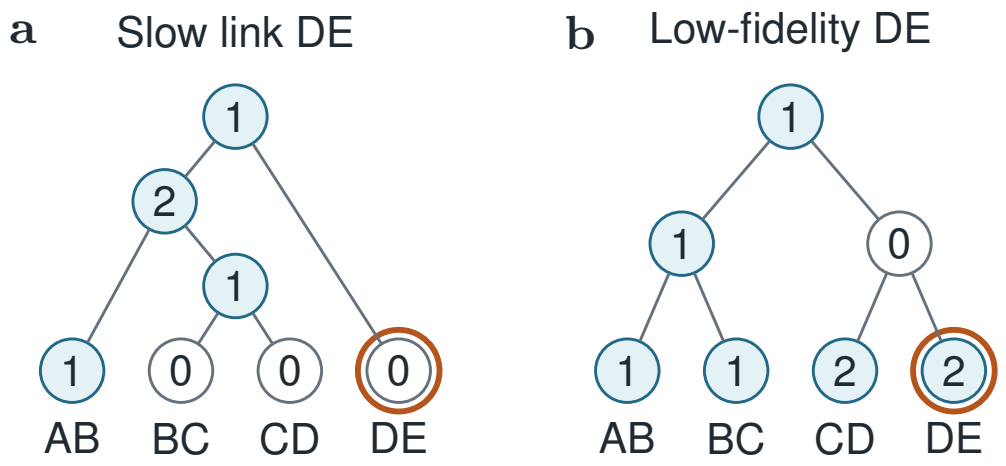
\begin{figure}[t]
  \centering
  \begin{tikzpicture}[protocol tree, x=7.2mm, y=5.6mm]
    \foreach \index/\offset/\panel/\heading/\ab/\bc/\cd/\de/\leftRounds/\rate in
      {0/0/a/Slow link DE/1/0/0/0/0/0.85,
       1/5.1/b/Low-fidelity DE/1/1/2/2/1/4.80} {
      \begin{scope}[shift={(\offset,0)}]
        \node[anchor=west,font=\bfseries\small] at (-.75,4) {\panel};
        \node at (1.5,4) {\heading};
        \foreach \x/\span/\rounds in {0/AB/\ab,1/BC/\bc,2/CD/\cd,3/DE/\de} {
          \ifnum\rounds>0
            \node[distilled link] (leaf\x) at (\x,0) {\rounds};
          \else
            \node[protocol link] (leaf\x) at (\x,0) {0};
          \fi
          \node[anchor=north] at (leaf\x.south) {\span};
        }
        \node[circle, faulty link, minimum size=5.4mm, inner sep=0pt] at (leaf3) {};
        \node[distilled link] (root) at (1.5,3) {1};
        \ifnum\index=0\relax
          \node[distilled link] (bd) at (1.5,1) {1};
          \node[distilled link] (ad) at (.85,2) {2};
          \draw[protocol branch] (bd)--(leaf1) (bd)--(leaf2)
            (ad)--(leaf0) (ad)--(bd) (root)--(ad) (root)--(leaf3);
        \else
          \ifnum\leftRounds>0
            \node[distilled link] (ac) at (.5,1.5) {\leftRounds};
          \else
            \node[protocol link] (ac) at (.5,1.5) {0};
          \fi
          \node[protocol link] (ce) at (2.5,1.5) {0};
          \draw[protocol branch] (root)--(ac)--(leaf0) (ac)--(leaf1)
            (root)--(ce)--(leaf2) (ce)--(leaf3);
        \fi
      \end{scope}
    }
  \end{tikzpicture}
  \caption{\textbf{Optimal protocols for localized hardware heterogeneities.}
    Protocols (see Fig.~\ref{fig:binary_tree_notation}) with the highest BBM92 secret-key rate for a given hardware scenario, among all the swap--distill trees ($\beta=2$, no cutoff) for a five-node chain under the optimistic model (see Table~\ref{tab:hardware}).
    \textbf{a}, The slow link $DE$, with one tenth of the generation success probability of the other links, is swapped last.
    \textbf{b}, The low-fidelity elementary link $DE$ and its adjacent are each distilled twice.}
  \label{fig:localized-heterogeneity}
\end{figure}

We now study how hardware heterogeneities can affect the performance of repeater chains.
We consider two five-node chains in which a single \emph{faulty} link differs from the optimistic model with amplitude damping (cf.~Table~\ref{tab:hardware}).
In the first hardware scenario (a), the \ac{heg} success probability on the rightmost link ($DE$) is one tenth of that on the other links; we call $DE$ the \emph{slow} link in this scenario.
In the second (b), the source fidelity of $DE$ is reduced from $0.970$ to $0.873$.
For each scenario, we bruteforce the space of all protocols that achieve end-to-end entanglement, consisting of $|P|=10{,}935$ swap--distill trees (see Fig.~\ref{fig:binary_tree_notation}) with $\beta=2$ and no cutoff.
Figure~\ref{fig:localized-heterogeneity} shows the protocols yielding the highest SKR.

In the first scenario (Fig.~\ref{fig:localized-heterogeneity}a), the best protocol swaps the elementary links $BC$ and $CD$ first. 
The resulting link $BD$ and the elementary link $AB$ are each distilled once and then swapped.
The protocol distills $AD$ twice before swapping it with the slow link $DE$, and distills the end-to-end link once.
Thus, the slow link $DE$ is swapped last; the swaps and distillation rounds that produce $AD$ are needed to balance the preparation times of $AD$ and $DE$ involved in the final swap.
The protocol yields $0.850$ bits per second, whereas every swap-only tree gives zero SKR on this hardware, with distillation being crucial to give positive SKR.

In the second scenario (Fig.~\ref{fig:localized-heterogeneity}b), the best protocol performs nested swapping (doubling) and distills both $DE$ and its neighbor $CD$ twice before swapping them, yielding $4.800$ bits per second.
The two distillation rounds on $DE$ mitigate the source errors of the faulty link, whereas the rounds on $CD$ help balance the preparation times of the two links before they are swapped.

\begin{figure*}[t]
  \centering
  \includegraphics[width=\linewidth]{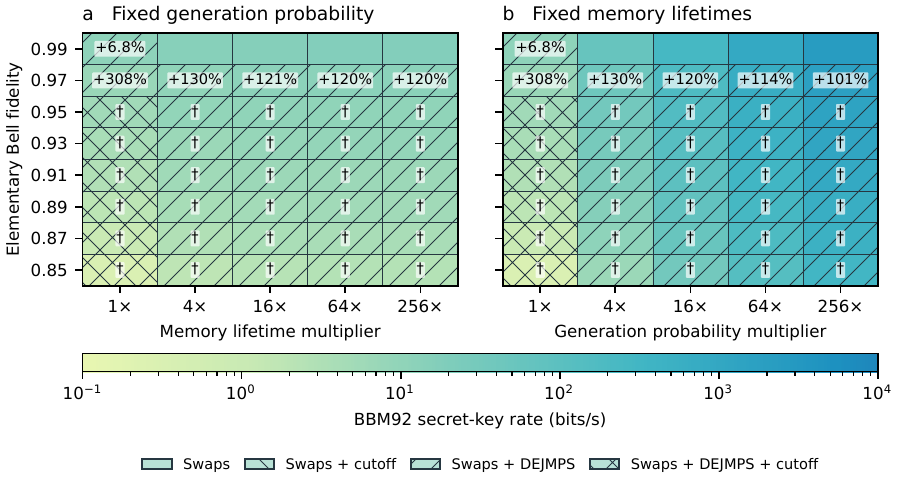}
  \caption{\textbf{Best protocols and SKR found in a five-node chain under the optimistic model.}
  Color gives the highest BBM92 secret-key rate.
  We vary the fidelity of elementary links.
  \textbf{a}, At fixed generation probability \mbox{($p_{\rm gen}=2.7275\times10^{-3}$)}, we scale both memory lifetimes.
  \textbf{b}, At fixed memory lifetimes ($T_1=2.40\,\mathrm{s}$ and $T_2=1.71\,\mathrm{s}$), we scale the generation probability.
  Hatching identifies if the optimal protocol found performs only swaps, if it also includes a cutoff or if it performs at least one distillation round (DEJMPS). 
  Percentages give the increase in SKR, for the optimal protocol, over the best swap-only protocol without a cutoff; a dagger highlights when the optimal protocol yields a positive SKR where the protocol doing only swaps gives zero.
  }
  \label{fig:metro-regimes}
\end{figure*}
\subsection{Key-rate comparison of protocols in the optimistic model}\label{sec:metro-results}

We study when distillation and cutoffs improve the end-to-end BBM92 key rate in a chain of four 10-km links under the optimistic hardware model introduced above (see Table~\ref{tab:hardware}).

In Fig.~\ref{fig:metro-regimes}a, for each elementary-link fidelity $F_0$, we vary both memory lifetimes while holding the \ac{heg} success probability fixed at \mbox{$p_{\rm gen}=2.7275\times10^{-3}$} per attempt.
In Fig.~\ref{fig:metro-regimes}b, we vary $p_{\rm gen}$ with the memory lifetimes fixed at \mbox{$T_1=2.40\,\mathrm{s}$} and \mbox{$T_2=1.71\,\mathrm{s}$}.
At each hardware setting, we search over swap order, distillation placement (with \mbox{$\beta=1$}), and global cutoff using Bayesian optimization.
Methods, \secref{sec:BayesianAlgorithm}, describes how the Bayesian optimization searches for the optimal protocol.

\begin{figure*}[t]
  \centering
  \includegraphics[width=\linewidth]{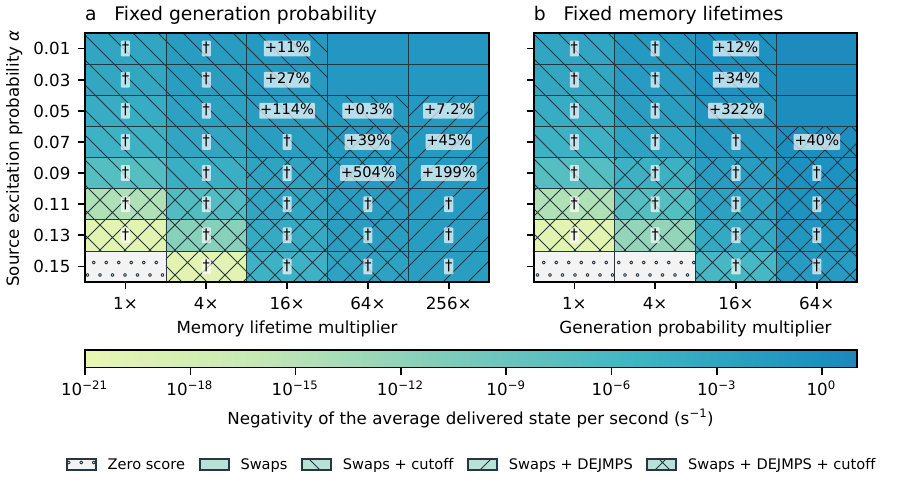}
  \caption{\textbf{Best protocols and utility found in a five-node chain under the trapped-ion model.}
  Color gives the highest negativity per second (utility). 
  We vary the excitation $\alpha$.
  \textbf{a}, At fixed generation probability ($p_{\rm gen}=6.545\times10^{-3}$), we scale both memory lifetimes.
  \textbf{b}, At fixed memory lifetimes ($T_1=1.16\,\mathrm{s}$ and $T_2=1.10\,\mathrm{s}$), we scale the generation probability.
  Hatching identifies if the optimal protocol found performs only swaps, if it also includes a cutoff or if it performs at least one distillation round (DEJMPS). 
  Percentages give the increase in utility, for the optimal protocol, over the best swap-only protocol without a cutoff; a dagger highlights when the optimal protocol yields a positive negativity per second where the protocol doing only swaps gives zero. Dots indicate that all protocols yield zero negativity.}
  \label{fig:ion-regimes}
\end{figure*}
Figure~\ref{fig:metro-regimes} shows the best protocol found at each hardware setting (cell). 
Most cells are marked with a dagger ($\dagger$); at each of these settings, every swap-only protocol without a cutoff yields zero SKR, while the best protocol found --- using distillation and possibly a cutoff --- gives a positive SKR.
For instance, at the lowest source fidelity and memory lifetime, distilling every intermediate link once is enough to produce a small positive key rate ($1.4\times10^{-3}$~bits/s), and adding a cutoff further improves it to $0.32$~bits/s.
Here, distillation suppresses errors already present at heralding, while the cutoff limits memory noise.
Further analyses show that distillation gives the highest contribution in increasing the SKR in this model (Supplementary Note~3).
In particular, in all settings with $F_0\le0.95$, removing distillation from the optimal protocol yields zero SKR, whereas removing its cutoff just reduces the SKR.
This is because the mean preparation time of elementary links is well within both memory lifetimes $T_1$ and $T_2$ (cf.~Table~\ref{tab:hardware}), making a cutoff unnecessary for achieving a positive SKR.
Figure~\ref{fig:metro-regimes} also shows that cutoff and distillation can be detrimental.
For instance, at the highest source fidelity ($F_0=0.99$), swapping alone gives the highest SKR at every setting except for the lowest memory lifetimes.
These results extend earlier studies of distillation placement~\cite{LaCorte_2025} and of cutoffs~\cite{Li_2021,Inesta_2023,Haldar_2024_RL} to the joint choice of the two under amplitude damping.

\subsection{Negativity-based comparison of protocols in the trapped-ion model}\label{sec:ion-regimes}
We study when distillation and cutoffs increase the negativity per second (utility) in a chain of four \mbox{10-km} links under the trapped-ion hardware model (see Table~\ref{tab:hardware}), where each elementary link is generated using the single-photon source of Liu et al.\cite{Liu_2026} (cf.~Eq.~\eqref{eq:ion-source}).

In Fig.~\ref{fig:ion-regimes}a, for each excitation probability $\alpha$ of the elementary links, we vary both memory lifetimes at fixed \ac{heg} success probability $p_{\rm gen}=6.545\times10^{-3}$ per attempt.
In Fig.~\ref{fig:ion-regimes}b, we vary $p_{\rm gen}$ while keeping memory lifetimes fixed at \mbox{$T_1=1.16\,\mathrm{s}$} and \mbox{$T_2=1.10\,\mathrm{s}$}.
At each hardware setting, we use Bayesian optimization (see Methods, \secref{sec:BayesianAlgorithm}) to search for the protocol that maximizes utility.

Figure~\ref{fig:ion-regimes} shows the utility of the best protocol found at each hardware setting.
The percentage in each cell gives the increase in utility over the best swap-only protocol without a cutoff.
A dagger ($\dagger$) indicates that the best protocol found yields positive utility while every swap-only protocol without a cutoff yields zero.
At most hardware settings, the best protocol found uses a cutoff.
This is because, at the reference setting (cf.~Table~\ref{tab:hardware}), the mean preparation time of elementary links is comparable to the memory lifetimes; thus, a cutoff is crucial to limit decoherence in memory.
Distillation is beneficial when \(\alpha\) is high, at almost every value of $p_{\rm gen}$, to counter source errors.
At the same time, as in the optimistic model (cf.~Fig.~\ref{fig:metro-regimes}), distillation and cutoffs can also reduce performance.
If the \ac{heg} success probability $p_{\rm gen}$ is too low, decoherence during preparation of the additional pair can make distillation detrimental.
At the longest memory lifetimes, the best protocols found at any excitation probability do not use a cutoff.
This confirms that a cutoff can be beneficial when decoherence in memory is strong but detrimental otherwise.
For these reasons, at sufficiently low $\alpha$ and high $T_1,T_2$, swap-only is optimal.
At $\alpha=0.15$ and $64\times$ the lowest \ac{heg} success probability (Fig.~\ref{fig:ion-regimes}b), only protocols combining both techniques deliver an entangled average state.
In 12 of the 64 hardware settings considered, removing either the cutoff or the distillation rounds from the best protocol found gives zero utility (Supplementary Note~3).

\subsection{Postselection in the trapped-ion model}\label{sec:ion-postselection}

Finally, we study how postselection can be used to trade delivery rate for entanglement, in a chain of four 10-km links at the trapped-ion reference setting (\mbox{$\alpha=0.10$}, Table~\ref{tab:hardware}).
We compare all five swap trees without distillation, with and without a cutoff.
At each swap, we choose whether to accept all four Bell outcomes, only $\Phi^\pm$ or only $\Psi^\pm$.
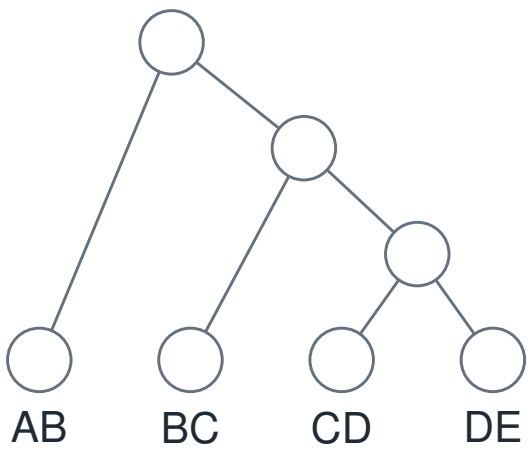
\begin{figure}[tb]
  \centering
  \begin{tikzpicture}[protocol tree, x=10mm, y=7mm]
    \foreach \x/\span in {0/AB,1/BC,2/CD,3/DE} {
      \node[protocol link] (leaf\x) at (\x,0) {};
      \node[anchor=north] at (leaf\x.south) {\span};
    }
    \foreach \site/\x/\y in {D/2.5/1,C/1.75/2,B/0.875/3}
      \node[protocol link] (\site) at (\x,\y) {};
    \draw[protocol branch] (leaf2)--(D)--(leaf3)
      (leaf1)--(C)--(D) (leaf0)--(B)--(C);
  \end{tikzpicture}
  \caption{\textbf{Swap tree with the highest negativity per second in the trapped-ion model.}
  The leaves are the four 10-km links. Reading from the leaves to the root, the swaps at $D$, $C$ and $B$ produce $CE$, $BE$ and $AE$, respectively. Each swap accepts only $\Phi^\pm$ and uses a 30-ms cutoff.}
  \label{fig:ion-postselection}
\end{figure}
Figure~\ref{fig:ion-postselection} shows the protocol with the highest negativity per second among those tested.
Interestingly, even though the chain is homogeneous, the best protocol swaps sequentially from right to left (\mbox{$D\to C\to B$}), accepting only $\Phi^\pm$ at each swap and using a 30-ms cutoff.
By contrast, accepting all outcomes gives zero negativity for every swap tree and cutoff tested.
Without a cutoff, the negativity is zero for every swap tree and every choice of accepted Bell outcomes tested.
For the tree and cutoff in Fig.~\ref{fig:ion-postselection}, accepting only $\Phi^\pm$ at each swap increases the mean delivery time by a factor of about eight, but yields an entangled average state with non-zero negativity ($8.41\times10^{-3}$).
The fidelity with $\ket{\Phi^+}$ rises from $0.47287$ to $0.47673$; it remains below $1/2$, confirming that fidelity alone does not certify the entanglement detected by negativity.
To see why the choice of parity matters, consider two elementary links (Eq.~\eqref{eq:ion-source}) that were both falsely heralded because of double excitation, so that both are in the state $\ket{01}$.
Given their joint state, the inner qubits measured by swapping are $\ket{10}$;
thus, the Bell measurement can only give a $\Psi^\pm$ outcome.
Accepting only $\Phi^\pm$ filters out these events at the cost of preparing both pairs again.

To test whether a Bell-diagonal approximation captures this effect, we replace each elementary state by its Bell-diagonal twirl and each memory channel by its Pauli twirl.
We keep the swap order and cutoff of Fig.~\ref{fig:ion-postselection} fixed.
For Bell-diagonal inputs, all four Bell outcomes give the same corrected state for a given pair of inputs (Eq.~\eqref{eq:x-swap-selected}).
The approximation thus misses the advantage of postselection, predicting a separable average state whether we accept all outcomes or only $\Phi^\pm$ at each swap (Supplementary Table~S3).

The preferred swap order depends on how the source asymmetry interacts with amplitude damping and the imperfect Pauli correction on the right qubit ($F_{\rm BSM}$).
At the second swap, a fresh $\ket{01}$ error passes the $\Phi^\pm$ test only if the stored qubit matches the incoming bit, which is $1$ when we extend the link to the left and $0$ when we extend it to the right.
Amplitude damping increases the population of $\ket{0}$, making right-to-left swapping more effective at rejecting these errors.
To test this explanation, we reverse the error on every elementary link, replacing Eq.~\eqref{eq:ion-source} by
\begin{equation}\label{eq:ion-source-reversed}
  \rho_{\rm id}^{\rm rev}(\alpha)=(1-\alpha)\ket{\Phi^+}\!\bra{\Phi^+}
                  +\alpha\ket{10}\!\bra{10}.
\end{equation}
This exchanges the roles of $0$ and $1$ in the matching condition above, while preserving the source fidelity.
Keeping the same setup, with $\Phi^\pm$ postselection and the 30-ms cutoff fixed, we now find that left-to-right swapping ($B\to C\to D$) gives the highest negativity per second among the five trees (Supplementary Note~4).

\section{Discussion}

We have presented a deterministic algorithm for evaluating repeater protocols with X states under Pauli noise and amplitude damping.
The algorithm accounts for heterogeneous hardware, classical communication, postselected swapping, distillation and cutoffs.
The cost per operation scales quasilinearly with the time horizon, as in the Werner-state algorithm of Li et al.~\cite{Li_2021}, with only a constant-factor slowdown in our benchmarks.

We studied how considering source errors and memory noise observed in experimental setups affects which protocol is optimal.
For instance, we compared a memory model with pure dephasing to one with both dephasing and amplitude damping.
Including amplitude damping shifted the optimal placement of distillation from the elementary links to the end-to-end link, where it can suppress errors accumulated while waiting for intermediate links.

In heterogeneous chains, when one elementary link had a lower generation success probability, the optimal protocol swapped it last. When one link had lower source fidelity, the optimal protocol distilled it as much as possible before swapping it.

Our algorithm allows us to study distillation, cutoffs and postselection, which are three complementary mechanisms for trading delivery rate for state quality.
Modeling all three in a common framework revealed new ways to increase the utility of a protocol by combining cutoffs with either distillation or postselection.
In particular, distillation is beneficial against source errors, while a cutoff limits the memory noise accumulated during storage.
When mean preparation times are comparable to memory lifetimes, the noise accumulated while the earlier link waits for the later one can make distillation detrimental.
By limiting this wait, a cutoff can make distillation effective.
Thus, in some regimes, only protocols combining both mechanisms delivered an entangled average state.
Finally, postselection can suppress the effects of source errors at the cost of a lower delivery rate.
For instance, in our study, combining postselection with a cutoff yielded an entangled average state, whereas accepting all Bell outcomes yielded a separable one for every swap order and cutoff tested.
In this example, we also showed that a simplified error model could not identify the best postselection strategy among those tested.

To conclude, our results suggest that characterizing elementary links through their generation rate and fidelity alone may be insufficient for accurate protocol evaluation and optimization. 
Crucially, the structure of source errors and the physical mechanisms of memory noise can change both the predicted performance of a protocol and which protocol is optimal.

\section{Methods}\label{sec:methods}

\subsection{State representation}\label{sec:x-basis-conversion}

We rewrite the X state of Eq.~\eqref{eq:x-matrix} in the two-qubit Pauli operator basis $\{P\otimes Q : P,Q\in\{I,X,Y,Z\}\}$, of which only the six elements, defined as the set $\mathcal S=\{I\otimes I,I\otimes Z,Z\otimes I,Z\otimes Z,X\otimes X,Y\otimes Y\}$, have non-zero coefficients.

These operators are orthogonal under the Hilbert--Schmidt inner product \mbox{$\langle A,B\rangle=\operatorname{Tr}(A^\dagger B)$}, i.e.,
\[
    \langle P\otimes Q,P'\otimes Q'\rangle = 4\delta_{PP'}\delta_{QQ'},
\]
motivating the factor of $1/4$ in Eq.~\eqref{eq:x-coordinate-trace}.
A single-qubit Pauli channel has the form
\[
  \mathcal P(\rho)=\sum_{P\in\{I,X,Y,Z\}}p_P\,P\rho P,
\]
where $p_P\geq 0$ and $\sum_P p_P=1$. 
Pauli channels are diagonal in the Pauli basis.
At each endpoint $k\in\{L,R\}$, the Pauli channel $\mathcal P_k$ has eigenvalues $\mu_{Q,k}$ defined by
\begin{equation}\label{eq:pauli-eigenvalues}
  \mathcal P_k(Q)=\mu_{Q,k}Q,\qquad Q\in\{I,X,Y,Z\}.
\end{equation}
When the two Pauli channels act independently, their joint action on a basis operator is
\[
    (\mathcal P_L\otimes\mathcal P_R)(P\otimes Q) = \mu_{P,L}\mu_{Q,R}(P\otimes Q),
\]
and 
$ 
  c'_{PQ} = \mu_{P,L}\mu_{Q,R}c_{PQ}
$
is the corresponding updated coordinate.
For example, phase flips on the left endpoint with probability $p_Z$ multiply $c_{XX}$ by $1-2p_Z$ and leave $c_{ZZ}$ unchanged.

Thus, when we compose Pauli channels, we multiply their eigenvalues coordinate by coordinate.
Goodenough et al.~\cite{goodenough2024noise} use this property in a four-coefficient representation of Bell-diagonal states, corresponding to $c_{II}$, $c_{XX}$, $c_{YY}$ and $c_{ZZ}$ in our notation. 
They obtain the channel eigenvalues by Fourier transforming the error probabilities on the single-qubit Pauli group modulo phase, $\{[I],[X],[Y],[Z]\}\cong\mathbb Z_2\times\mathbb Z_2$.

We extend this representation to X states by including $c_{IZ}$ and $c_{ZI}$, which capture local population biases such as those introduced by amplitude damping. The action of this channel on a single-qubit state $\rho$ can be described by
\begin{equation}\label{eq:memory-kraus}
\begin{aligned}
  \mathcal A_{\eta_k}(\rho)
    &= \sum_{j=0}^{1} K_{j,k}\rho K_{j,k}^\dagger,\\
  K_{0,k} &= \ket{0}\!\bra{0}+\sqrt{\eta_k}\ket{1}\!\bra{1},\\
  K_{1,k} &= \sqrt{1-\eta_k}\ket{0}\!\bra{1},
\end{aligned}
\end{equation}
where $\eta_k\in[0,1]$ is the excited-state survival probability.
Amplitude damping maps $I$ to $I+(1-\eta_k)Z$ and contracts $X$, $Y$ and $Z$.
Thus, applying it at both endpoints introduces $I\otimes Z$ and $Z\otimes I$ terms. %
Adding these two operators to the four Bell-diagonal basis operators gives the set $\mathcal S$, whose span is preserved by amplitude damping and Pauli noise and hence by their composition in Eq.~\eqref{eq:memory-transfer}.
In our representation, $c_{II},c_{IZ},c_{ZI},c_{ZZ}$ are the unnormalized Walsh--Hadamard transform~\cite{ODonnell_2014} of the computational-basis populations in Eq.~\eqref{eq:x-matrix},
\begin{equation}\label{eq:x-populations}
  \begin{aligned}
    c_{II} &= a+b+c+d, & c_{IZ} &= a-b+c-d,\\
    c_{ZI} &= a+b-c-d, & c_{ZZ} &= a-b-c+d,
  \end{aligned}
\end{equation}
while $c_{XX}=2(w+z)$ and $c_{YY}=2(z-w)$ are the remaining coordinates.

Some of these coordinates have a direct physical interpretation. For a normalized state, $c_{ZZ}$ is the probability that two $Z$-basis measurements agree minus the probability that they differ. The $Z$-basis quantum bit error rate for the $\Phi^+$ target is therefore $e_Z=(1-c_{ZZ})/2$, which is used to compute the BBM92 secret-key rate in Eq.~\eqref{eq:bbm92-rate}. 

\subsubsection{Memory noise}\label{sec:memory-noise}

We assume that a qubit stored in a quantum memory $k\in\{L,R\}$ for time $\Delta t$ undergoes amplitude damping followed by Pauli noise, i.e., \mbox{$\mathcal E_k=\mathcal P_k\circ\mathcal A_{\eta_k}$}.
We use the eigenvalues $\mu_{Q,k}$ and the survival probability $\eta_k$ defined in Eq.~\eqref{eq:pauli-eigenvalues} and in Eq.~\eqref{eq:memory-kraus}, respectively, to describe Pauli and amplitude damping noise while the qubit is stored in memory;
$\eta_k$ and $\mu_{Q,k}$ depend on $\Delta t$ as follows. 
The amplitude-damping rate $\kappa_k$ sets the excited-state survival probability $\eta_k(\Delta t)=e^{-\kappa_k\Delta t}$. 
The Pauli-mode decay rates $\Gamma_{Q,k}$ set the eigenvalues $\mu_{Q,k}(\Delta t)=e^{-\Gamma_{Q,k}\Delta t}$ for $Q\in\{X,Y,Z\}$. 
We introduce abbreviations for the contraction $q_k$ of the $Z$ component, the population shift $u_k$ and the contractions $r_{X,k},r_{Y,k}$ of the $X$ and $Y$ components 
\begin{equation}\label{eq:x-channel}
\begin{aligned}
  q_k = \mu_{Z,k}\eta_k,\qquad u_k = \mu_{Z,k}(1-\eta_k),\\
  r_{X,k}=\mu_{X,k}\sqrt{\eta_k},\qquad r_{Y,k}=\mu_{Y,k}\sqrt{\eta_k}.
\end{aligned}
\end{equation}

The memory lifetime $T_{1,k}$ sets the decay of the excited-state population caused by amplitude damping.
The memory lifetime $T_{2,k}$ sets the decay of the off-diagonal density-matrix elements.
We convert the lifetimes in Table~\ref{tab:hardware} to rates using
\begin{equation}\label{eq:memory-lifetime-rates}
\begin{gathered}
  \kappa_k=\frac{1}{T_{1,k}},\qquad \Gamma_{Z,k}=0,\\
  \Gamma_{X,k}=\Gamma_{Y,k}=\frac{1}{T_{2,k}}-\frac{1}{2T_{1,k}} .
\end{gathered}
\end{equation}

A link stored in the memories of its two endpoints evolves as $\widetilde\rho'=(\mathcal E_L\otimes\mathcal E_R)(\widetilde\rho)$.
In the coordinates of Eq.~\eqref{eq:x-coordinates}, the tensor product of the transfer matrices in Eq.~\eqref{eq:memory-transfer} gives
\begin{equation}\label{eq:x-noise}
  \mathbf c' =
    \begin{pmatrix}
      c_{II}\\
      u_R c_{II} + q_R c_{IZ}\\
      u_L c_{II} + q_L c_{ZI}\\
      \begin{aligned}
        &u_L u_R c_{II} + u_L q_R c_{IZ}\\
        &\quad + q_L u_R c_{ZI} + q_L q_R c_{ZZ}
      \end{aligned}\\
      r_{X,L} r_{X,R} c_{XX}\\
      r_{Y,L} r_{Y,R} c_{YY}
    \end{pmatrix}.
\end{equation}
This map preserves the trace.

\subsubsection{Swapping and postselection}\label{sec:swapping}

Let $\widetilde\rho_{AA'}$ and $\widetilde\sigma_{B'B}$ be the two input states for swapping.
The Bell measurement acts on the inner qubits $A'B'$.
For outcome $\chi$, the Pauli correction $U_\chi$ acts on qubit $B$. 
In the order $(\Phi^+,\Phi^-,\Psi^+,\Psi^-)$, the corrections are $(I,Z,X,XZ)$, up to global phases. 
The protocol specifies a nonempty set $S\subseteq\{\Phi^+,\Phi^-,\Psi^+,\Psi^-\}$ of outcomes that count as successful swaps. 
The unnormalized output is
\begin{equation}\label{eq:swap-general}
\begin{aligned}
  \widetilde\rho_{AB}^{S}
    &= \sum_{\chi\in S}
       (I_A\otimes U_\chi)\,\widetilde\rho_{AB}^{(\chi)}\,
       (I_A\otimes U_\chi^\dagger), \\
  \widetilde\rho_{AB}^{(\chi)}
    &= \bra{\chi}_{A'B'}
       \bigl(\widetilde\rho_{AA'}\otimes\widetilde\sigma_{B'B}\bigr)
       \ket{\chi}_{A'B'} .
\end{aligned}
\end{equation}

For X-state inputs, the two outcomes within each parity class ($\Phi^\pm$ or $\Psi^\pm$) give the same state after correction.
Indeed, invariance under conjugation by $Z\otimes Z$ allows us to move the $Z$ relating the two outcomes from $B'$ to $B$, where it is cancelled by the corresponding Pauli correction.
We can therefore describe any choice of accepted outcomes by the numbers $n_\Phi$ and $n_\Psi$ accepted in each class.
In Pauli--Fourier coordinates, Eq.~\eqref{eq:swap-general} then gives the unnormalized output state
\begin{equation}\label{eq:x-swap-selected}
 \widetilde{\mathbf c}_{S}=g
 \begin{pmatrix}
 a_{II}b_{II}+\sigma a_{IZ}b_{ZI}\\
 \sigma a_{II}b_{IZ}+a_{IZ}b_{ZZ}\\
 a_{ZI}b_{II}+\sigma a_{ZZ}b_{ZI}\\
 \sigma a_{ZI}b_{IZ}+a_{ZZ}b_{ZZ}\\
 a_{XX}b_{XX}\\
 -a_{YY}b_{YY}
 \end{pmatrix},
\end{equation}
with $g=(n_\Phi+n_\Psi)/4,\,\,\,\sigma=(n_\Phi-n_\Psi)/(n_\Phi+n_\Psi)$.
Selecting only $\Phi^+$ gives $(\sigma,g)=(1,1/4)$, keeping both $\Phi$ outcomes gives $(1,1/2)$, while keeping both $\Psi$ outcomes gives $(-1,1/2)$; 
when we accept all four outcomes, $(\sigma,g)=(0,1)$ gives Eq.~\eqref{eq:x-swap}. 
For normalized inputs, the first coordinate of Eq.~\eqref{eq:x-swap-selected} is the acceptance probability, which can be used to recover the normalized state.
Each $\Phi$ outcome has probability $(1+a_{IZ}b_{ZI})/4$ and each $\Psi$ outcome has probability $(1-a_{IZ}b_{ZI})/4$. 
Thus, population biases on the measured qubits can make the two classes occur with different probabilities, with also their corrected states being different.
Thus, beyond arising in optical entanglement swapping~\cite{Goebel_2008,vanLeent_2022}, 
postselection can also be used to trade rate for state quality, by accepting only the outcomes that yield better states.

\subsubsection{Choice of distillation protocol}\label{sec:purification-choice}

We consider \ac{bbpssw} and \ac{dejmps} as distillation schemes, and motivate the choice of using \ac{dejmps} in our analyses. 
Both distillation schemes use a \ac{bcnot} to perform a parity check, but they differ in the local operations they apply before and after this step.
In the \ac{bcnot}, each endpoint applies a CNOT with its qubit of pair $\mathbf a$ as the control and its qubit of the auxiliary pair $\mathbf b$ as the target.
Then, both qubits of $\mathbf b$ are measured in the computational basis and $\mathbf a$ is kept if the two results agree.
The projector onto the accepted outcomes $00$ and $11$ is $\Pi=(I\otimes I+Z\otimes Z)/2$ on $\mathbf b$.
For each Pauli observable $P\otimes Q$ on $\mathbf a$, we conjugate $(P\otimes Q)\otimes\Pi$ by the \ac{bcnot} and take its expectation value on the two input pairs. 
This gives the unnormalized output 
\begin{equation}\label{eq:x-dist}
  \widetilde{\mathbf c}_{\mathrm{parity}}
    =\frac12\begin{pmatrix}
        a_{II}b_{II}+a_{ZZ}b_{ZZ}\\
        a_{IZ}b_{II}+a_{ZI}b_{ZZ}\\
        a_{ZI}b_{II}+a_{IZ}b_{ZZ}\\
        a_{ZZ}b_{II}+a_{II}b_{ZZ}\\
        a_{XX}b_{XX}+a_{YY}b_{YY}\\
        a_{YY}b_{XX}+a_{XX}b_{YY}
      \end{pmatrix}.
\end{equation}

Here, the choice of control and target pairs matters because exchanging them can change the local $Z$ moments of the accepted state.
For normalized inputs, the first coordinate gives the probability that the two measurements on $\mathbf b$ agree, $(1+a_{ZZ}b_{ZZ})/2$.

BBPSSW uses Werner twirling to prepare its inputs and to return the accepted pair to Werner form after the parity check\cite{Bennett_1996}.
Taking $\Phi^+$ as reference, twirling the input coordinates gives \mbox{$\mathbf a=(1,0,0,\mathsf{w}_a,\mathsf{w}_a,-\mathsf{w}_a)$} and \mbox{$\mathbf b=(1,0,0,\mathsf{w}_b,\mathsf{w}_b,-\mathsf{w}_b)$}, where \mbox{$\mathsf{w}_i=(4F_i-1)/3$} for input fidelity $F_i$.
Applying Eq.~\eqref{eq:x-dist}, normalizing on acceptance and twirling gives 
\[ 
  \mathbf c_{\mathrm{BBPSSW}}=(1,0,0,\mathsf{w}',\mathsf{w}',-\mathsf{w}'),
\] with
\[
  \mathsf{w}'=\frac{\mathsf{w}_a+\mathsf{w}_b+4\mathsf{w}_a\mathsf{w}_b}{3(1+\mathsf{w}_a\mathsf{w}_b)}.
\]
Thus, Werner twirling maps all states with the same target fidelity to the same Werner state, averaging the three Bell error weights and removing local population biases.

We use DEJMPS to avoid Werner twirling and study how the distribution of Bell errors affects distillation~\cite{Deutsch_1996}.
Before the \ac{bcnot}, each input pair undergoes $R_X(\pi/2)$ on the left endpoint and $R_X(-\pi/2)$ on the right one.
Combining the rotations with the parity check gives Eq.~\eqref{eq:x-dejmps}.

\subsection{Recursive evaluation of protocols}\label{sec:readiness-factorization}

\textbf{Correctness of the recursion.}
Given the production times of the two input links, we can compute the success probability of a swap or distillation round and the average state on success from the two average input states.
This follows because (i) independent preparation makes the average joint state the product of the two average states, and (ii) the operation acts linearly on that joint state when we keep the output unnormalized, as shown in the following.
Let $t_i$ be the production time of input link $i$ and $\rho_i$ its state after the pair is stored in memory for $\Delta t_i=\max(t_1,t_2)-t_i+t_c$, where $i=1,2$ and $t_c$ is the classical communication delay.
Then $\mathbb E[\rho_i]$ denotes its average state conditioned on $t_1$ and $t_2$.
The unnormalized swap or distillation map $\mathcal M$ (Eqs.~\eqref{eq:x-swap-selected} and~\eqref{eq:x-dejmps}) is linear in the joint state $\rho_1\otimes\rho_2$, and hence linear in each link state when the other is fixed (bilinear).
For fixed $t_1,t_2$, we obtain the mean unnormalized output by applying the update rule once to the two average input states:
\[
  \begin{aligned}
    \mathbb E[\mathcal M(\rho_1\otimes\rho_2)]
    &= \mathcal M\!\left(\mathbb E[\rho_1\otimes\rho_2]\right)\\
    &= \mathcal M\!\left(\mathbb E[\rho_1]\otimes\mathbb E[\rho_2]\right).
  \end{aligned}
\]
The first equality uses linearity. The second uses independent link preparation, so the mean joint state is the product of the two mean link states.
This identity is crucial for the recursion because the output of one operation becomes an input to the next.
Different sequences of attempts and waiting times can produce a link at the same time $t$. We can discard the individual histories and retain only the probability of delivery at each time $t$ and the average state conditioned on delivery at that time.
We keep the outputs unnormalized while combining histories so that each contributes in proportion to its probability of success.
Normalizing each output separately would require dividing by a success probability that depends on the input states, making the update nonlinear in general.
We therefore sum the contributions of all histories leading to delivery at time $t$ before dividing by the probability of delivery at $t$.

\textbf{Factorization of the sum over production times.}
For $|t_1-t_2|\leq C$, let $H_{PQ}(t_1,t_2)$ be the $PQ$ coordinate of the mean unnormalized output.
In particular, $H_{II}(t_1,t_2)$ is the trace of the unnormalized output state and gives the overall probability of success given $t_1$ and $t_2$.
If link $i$ is ready at time $t_i$ with probability $p_i(t_i)$, this pair of times contributes $p_1(t_1)p_2(t_2)H_{PQ}(t_1,t_2)$ to the delivery bin at $\max(t_1,t_2)+t_c$.

Summing directly over all pairs $(t_1,t_2)$ costs $\mathcal O(t_{\mathrm{trunc}}^2)$. 
Following Li et al.~\cite{Li_2021}, we split the sum according to which of the two links is produced first. 
To see why this works, suppose $t_2\leq t_1$. 
Both links are stored for $t_c$, but the earlier link waits an additional $\Delta t = t_1-t_2$.
In the memory transfer matrix of Eq.~\eqref{eq:memory-transfer}, each entry is a finite sum of exponentials in $\Delta t$.
Each exponential factors as $e^{-\lambda(t_1-t_2)}=e^{-\lambda t_1}e^{\lambda t_2}$.
By bilinearity, each term in the update multiplies one coordinate from each link involved. Thus, within either ordering, each output coordinate is a sum of a fixed number of terms, with one factor depending only on $t_1$ and the other only on $t_2$:
\begin{equation}\label{eq:factorization}
  H_{PQ}(t_1,t_2)=\sum_j f_{PQ,j}(t_1)\,g_{PQ,j}(t_2).
\end{equation}

When $t_2\leq t_1$, we multiply $p_1(t_1)f_{PQ,j}(t_1)$ by the sum of $p_2(t_2)g_{PQ,j}(t_2)$ over the production times of the earlier link allowed by the cutoff. 
For example, with a cutoff of two bins, $t_1=5$ admits $t_2=3,4,5$. If their weighted terms are $0.10$, $0.08$ and $0.06$, the sum is $0.24$. 
As $t_1$ advances by one bin, we update this running sum by adding the new bin and removing any bin that leaves the cutoff window.
In the example above, at $t_1=6$, we add the term for bin 6 (say $0.04$) and remove the term for bin 3, updating the sum to $0.18$.
Applying the same calculation to $t_1<t_2$ gives all single-attempt bins in $\mathcal O(t_{\mathrm{trunc}})$ time. 
Following Li et al.\ (Eqs.~(11) and~(14) of Ref.~\citenum{Li_2021}),
we use fast Fourier transforms to convolve the time distribution of any number of failures with each coordinate of the unnormalized output state for a successful attempt.
The total cost per swap or distillation round is therefore $\mathcal O(t_{\mathrm{trunc}}\log t_{\mathrm{trunc}})$.

\subsection{Correctness checks}\label{sec:validation}
\begin{figure}[tb]
  \centering
  \includegraphics[width=\linewidth]{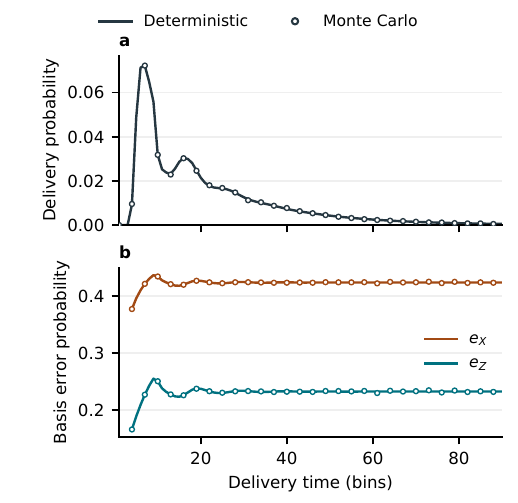}
  \caption{\textbf{Correctness check for a three-node swap--distill protocol.} The two elementary links have heterogeneous generation probabilities $0.48$ and $0.34$ per bin, different source states, and heterogeneous memory decay rates. The swap succeeds with probability $0.78$. The swap and final DEJMPS round have classical heralding delays of one and two bins, respectively, and both use a five-bin cutoff. \textbf{a}, Probability of delivery at time $t$. \textbf{b}, $X$- and $Z$-basis error probabilities conditioned on delivery at that time. 
  Lines show the predictions of our algorithm, whereas points show Monte Carlo estimates. 
  }
  \label{fig:validation}
\end{figure}

We check the correctness of our evaluation against Monte Carlo simulation.
We consider a three-node heterogeneous chain and a protocol combining swap and distillation with a cutoff.
In Fig.~\ref{fig:validation}, we compare the predictions of our algorithm with the results of 250,000 independent density-matrix Monte Carlo trials.
In the Monte Carlo trials, we represent states by density matrices, perform swaps using Bell projections with Pauli corrections, and perform distillation using the DEJMPS circuit.
At each time $t$, we compare the delivery probability and the $X$- and $Z$-basis error probabilities $e_{X}$ and $e_{Z}$ conditioned on delivery at that time (Eq.~\eqref{eq:basis-errors}).
The largest absolute difference in delivery probability per bin is $6.9\times10^{-4}$.

\subsection{Figures of merit}\label{sec:figure_of_merit}

Let $\bar\rho=\sum_t p_t\rho_t$ denote the average delivered state. Here $\rho_t$ is the end-to-end state conditioned on delivery at time $t$, and $p_t$ is the probability that a delivered pair arrives at that time.
Following Vardoyan and Wehner\cite{Vardoyan_2022}, we multiply a quality measure of $\bar\rho$ by the pair delivery rate so that each figure of merit accounts for both state quality and waiting time. 
The BBM92 secret-key rate measures usable secret bits per second. 
The negativity-based utility $U_{\mathcal N}$ is the negativity of the average delivered state per second; we use it to rank protocols even when the SKR is zero.

\subsubsection{Secret-key rate}

We evaluate the asymptotic secret fraction of the entanglement-based Bennett--Brassard--Mermin protocol (BBM92) on the average delivered state\cite{Bennett_1992,ShorPreskill_2000,Li_2021}. For target $\ket{\Phi^+}$, the basis error probabilities are computed as
\begin{equation}\label{eq:basis-errors}
  e_X = (1-c_{XX})/2, \quad
  e_Z = (1-c_{ZZ})/2.
\end{equation}
The secret-key rate is
\begin{equation}\label{eq:bbm92-rate}
  \mathrm{SKR}=\frac{[1-h_2(e_X)-h_2(e_Z)]_+}{\mathbb E[T]},
\end{equation}
where $[x]_+=\max(0,x)$, $h_2$ is the binary entropy and $\mathbb E[T]$ is the mean end-to-end delivery time in seconds.

\subsubsection{Negativity}

The negativity of $\bar\rho$ is
\begin{equation}\label{eq:negativity}
  \mathcal N(\bar\rho)
    =\frac{\lVert \bar\rho^{T_B}\rVert_1-1}{2}
    =\sum_{\lambda_i<0}|\lambda_i|,
\end{equation}
where $\lambda_i$ are the eigenvalues of the partial transpose on the right qubit~\cite{Vidal_2002}. For two qubits, it is positive exactly when $\bar\rho$ is entangled~\cite{Horodecki_1996}.
Our negativity-based utility is
\begin{equation}\label{eq:negativity-rate}
  U_{\mathcal N}=\frac{\mathcal N(\bar\rho)}{\mathbb E[T]} .
\end{equation}
The utility is zero when the average delivered state is separable. 
The partial transpose on the right qubit exchanges the coherences $w$ and $z$ between the two parity blocks. For $\bar\rho$ with entries as in Eq.~\eqref{eq:x-matrix}, it gives
\begin{equation}\label{eq:x-partial-transpose}
  \bar\rho^{T_B} =
  \begin{pmatrix}
    a & 0 & 0 & z \\
    0 & b & w & 0 \\
    0 & w & c & 0 \\
    z & 0 & 0 & d
  \end{pmatrix}.
\end{equation}
In the Pauli--Fourier coordinates of Eq.~\eqref{eq:x-coordinates}, this flips the sign of $c_{YY}$ because $Y^{\mathsf T}=-Y$ and $I$, $X$ and $Z$ are symmetric.

Each block contributes the magnitude of its smaller eigenvalue to the negativity when that eigenvalue is negative.
For the even ($+$) and odd ($-$) parity blocks of $\bar\rho^{T_B}$, let $s_\pm=c_{ZI}\pm c_{IZ}$ and $r_\pm=c_{XX}\pm c_{YY}$. 
The smaller eigenvalue of each parity block is
\[
  \lambda_\pm=\frac{1\pm c_{ZZ}-\sqrt{s_\pm^2+r_\pm^2}}{4}.
\]
Summing the magnitudes of the negative eigenvalues gives
\begin{equation}\label{eq:x-negativity}
\begin{aligned}
  4\mathcal N(\bar\rho)
    &=\bigl[\sqrt{s_+^2+r_+^2}-(1+c_{ZZ})\bigr]_+\\
    &\quad+\bigl[\sqrt{s_-^2+r_-^2}-(1-c_{ZZ})\bigr]_+ .
\end{aligned}
\end{equation}

\subsection{Enumeration and Bayesian search}\label{sec:BayesianAlgorithm}
\begin{figure}[tb]
  \centering
  \includegraphics[width=\linewidth]{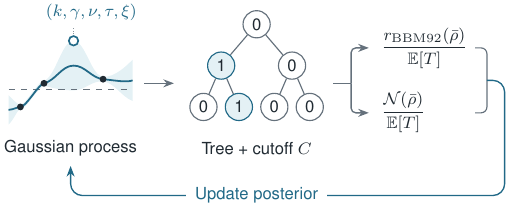}
  \caption{\textbf{Bayesian search over repeater protocols.} The curve shows the predicted rate, the shaded band shows its uncertainty, and filled points mark previous evaluations. The open circle marks the next proposal, which specifies a swap--distill tree and a cutoff. We use the BBM92 secret-key rate or the negativity per second as meaningful scores for protocols.}
  \label{fig:bayesian-search}
\end{figure}

Following La Corte et al.\cite{LaCorte_2025}, we define a space of repeater protocols as the set of swap--distill trees that distribute entanglement on a chain of $L$ elementary links, with up to $\beta$ rounds of distillation on each link at any level.
The shape of the tree determines the order of the swaps, and each vertex label gives the number of distillation rounds on its link.
The $L$ leaves follow the physical order of the elementary links along the chain. The number of full binary trees with this leaf order is the $(L-1)$th Catalan number\cite{LaCorte_2025}
\begin{equation}\label{eq:catalan-count}
  C_{L-1}=\frac{1}{L}\binom{2L-2}{L-1}.
\end{equation}
For each swap order, we can label each of the $2L-1$ vertices with any number of distillation rounds from $0$ to $\beta$. The size of the protocol space is
\begin{equation}\label{eq:tree-count}
  |P|=C_{L-1}(\beta+1)^{2L-1}.
\end{equation}

We search this space by bruteforce or, when we also optimize the cutoff, by a heuristic Bayesian search\cite{Frazier_2018}.
The challenge is to define an encoding of protocols that can guide the Bayesian search.
In fact, a single index would suffice to enumerate the protocols and perform the search, but it would not carry any semantic meaning about the swap orders and the distillation placements; La~Corte et al.\cite{LaCorte_2025} find that this encoding performs poorly in practice.
We follow their approach and encode qualitative features of each protocol:
the parameter $\gamma$ selects a swap tree from an ordering by \emph{degree of symmetry}, $k$ gives the \emph{total number of distillation rounds}, and
$\nu$ and $\tau$ govern the \emph{placement} of the $k$ distillation rounds.
In particular, to choose where to place these $k$ rounds, we number the vertices from the leaves to the root, and sample their indices from a normal distribution, allowing at most $\beta$ rounds per vertex;
$\nu$ and $\tau$ set the mean and initial standard deviation of the normal distribution used to draw vertex indices.
Increasing $\nu$ shifts the mean placement from the elementary links toward the end-to-end link.
Increasing $\tau$ leads to spreading the draws over more vertices.

We use the same cutoff $C$ for every swap and distillation round in a protocol.
This gives all nodes a single threshold to configure and adds only one coordinate to the search, regardless of the tree size.
This choice is also motivated by the study of Li et al.~\cite{Li_2021}; for nested protocols with evenly spaced nodes, they find that optimizing a separate cutoff at each nesting level yields little improvement in secret-key rate over an optimized global cutoff.

Useful cutoff thresholds can span several orders of magnitude. We therefore search continuously in $\xi=\log(1+C)$, which gives a fine resolution at short waits and a coarser resolution at long waits.
We map $\xi=0$ to a zero-wait cutoff and positive values to $\exp(\xi)-1$, rounded to the nearest positive integer. 
We also evaluate the no-cutoff counterpart of each proposed tree.
For the two hardware grids, we use $1{,}000$ distinct protocol proposals per setting (with seed 42), starting with a balanced swap-only tree and $C=0$.
We fit the Gaussian process after at least 20 usable observations and update it in batches of 16 proposals.
Figure~\ref{fig:bayesian-search} illustrates one iteration of the search. 
We fit a Gaussian process to previous scores using scikit-learn\cite{Pedregosa_2011} to predict the rate and its uncertainty for each candidate in the next batch\cite{Frazier_2018}.
We favor candidates with high predicted rates or enough uncertainty to improve on the best rate found so far, striking a balance between exploitation and exploration.
We report results only if both inputs to the final operation are ready within the time horizon with probability at least $99.9\%$ and the estimates pass numerical stability checks.

\subsection*{Use of AI in manuscript preparation}

The authors used the AI coding assistant Codex (OpenAI) to edit the text of this manuscript for clarity, consistency and style.

\subsection*{Code availability}

The algorithm and the scripts that produce all results of this study are available at \url{https://github.com/LorenzoLaCorte/lilla/tree/v1.0.0} under open-source licenses (Apache License 2.0 and MIT License; see the \texttt{LICENSE} file). 
The version used for this manuscript (v1.0.0) is archived at Zenodo (\url{https://doi.org/10.5281/zenodo.25414634}).
For each experiment, the repository provides commands to rerun the numerical evaluation, to regenerate the figure or table from the archived data, and to verify the reported values.

\backmatter

\section*{Data availability}

The numerical data supporting the findings of this study are available in the \texttt{data/paper} directory of release v1.0.0 of the code repository (\url{https://github.com/LorenzoLaCorte/lilla/tree/v1.0.0}), archived at Zenodo (\url{https://doi.org/10.5281/zenodo.25414634}).
For each numerical test, it contains the evaluated protocols with their entire output.

\section*{Acknowledgements}

K.G. acknowledges support from the Alexander von Humboldt Foundation.
This work was partially funded by the Swiss National Science Foundation with grant no. 243004 and the Hasler Foundation grants no. 23086 and 2024-09-27-175.
The funders played no role in study design, data collection, analysis and interpretation of data, or the writing of this manuscript.

\section*{Author contributions}
L.L.C., P.H., and K.G.~derived the state representation.
L.L.C., with support from M.K., implemented the algorithm and conducted the numerical analyses.
S.S.~provided feedback throughout the project.
L.L.C.~was the main writer of the manuscript. 
P.H., K.G., and P.E.~contributed to writing and revising the manuscript.
D.E.~defined the research problem and provided active feedback at every stage of the project.

\section*{Competing interests}
All authors declare no financial or non-financial competing interests.

\bibliography{bib}

\end{document}